\documentclass[%
 reprint,
superscriptaddress,
 amsmath,amssymb,
 aps,
 prd
]{revtex4-2}

\usepackage{graphicx}
\usepackage{dcolumn}
\usepackage{bm}
\usepackage{xcolor}
\usepackage{hyperref}
\usepackage{orcidlink}

\newcommand{\kms}{$\mathrm{km\,s^{-1}}$}

\newcommand{\gagamma}{$|g_{a\gamma \gamma}|$}
\newcommand{\sigmadm}{$\Sigma_\mathrm{DM}$}

\begin{document}

\preprint{APS/123-QED}

\title{Novel constraints on dark-matter decays using COMAP line intensity mapping}

\author{Delaney A.~Dunne\,\orcidlink{0000-0002-5223-8315}}
\affiliation{California Institute of Technology, 1200 E. California Blvd., Pasadena, CA 91125, USA}
\affiliation{Department of Physics, McGill University, 3600 rue University, Montreal, QC H3A 2T8, Canada}
\affiliation{Trottier Space Institute, McGill University, 3550 rue University, Montreal, QC H3A 2A7, Canada}

\author{Finneas Moser}
\affiliation{California Institute of Technology, 1200 E. California Blvd., Pasadena, CA 91125, USA}

\author{Kieran A.~Cleary\,\orcidlink{0000-0002-8214-8265}}
\affiliation{California Institute of Technology, 1200 E. California Blvd., Pasadena, CA 91125, USA}

\author{J.~Richard Bond\,\orcidlink{0000-0003-2358-9949}}
\affiliation{Canadian Institute for Theoretical Astrophysics, University of Toronto, 60 St. George Street, Toronto, ON M5S 3H8, Canada}
\affiliation{Department of Physics, University of Toronto, 60 St.~George Street, Toronto, ON, M5S 1A7, Canada}
\affiliation{David A.~Dunlap Department of Astronomy, University of Toronto, 50 St.~George Street, Toronto, ON, M5S 3H4, Canada}

\author{Patrick C.~Breysse\,\orcidlink{0000-0001-8382-5275}}
\affiliation{Department of Physics, Southern Methodist University, Dallas, TX 75275, USA}

\author{Dongwoo T.~Chung\,\orcidlink{0000-0003-2618-6504}}
\affiliation{Department of Astronomy, Cornell University, Ithaca, NY 14853, USA}

\author{Dustin Davis\,\orcidlink{0000-0002-8925-9769}}
\affiliation{Department of Astronomy, The University of Texas at Austin,
2515 Speedway Boulevard, Stop C1400, Austin, TX 78712, USA}

\author{Hans Kristian Eriksen\,\orcidlink{0000-0003-2332-5281}}
\affiliation{Institute of Theoretical Astrophysics, University of Oslo, P.O. Box 1029 Blindern, N-0315 Oslo, Norway}

\author{Daniel J. Farrow\,\orcidlink{0000-0003-2575-0652}}
\affiliation{E. A. Milne Centre for Astrophysics
University of Hull, Cottingham Road, Hull, HU6 7RX, UK}
\affiliation{Centre of Excellence for Data Science,
Artificial Intelligence \& Modelling (DAIM),
University of Hull, Cottingham Road, Hull, HU6 7RX, UK}

\author{Joshua Ott Gundersen\,\orcidlink{0000-0002-7524-4355}}
\affiliation{Department of Physics, University of Miami, 1320 Campo Sano Avenue, Coral Gables, FL 33146, USA}

\author{Gary J. Hill\,\orcidlink{0000-0001-6717-7685}}
\affiliation{McDonald Observatory, The University of Texas at Austin,
2515 Speedway Boulevard, Stop C1402, Austin, TX 78712, USA}
\affiliation{Department of Astronomy, The University of Texas at Austin,
2515 Speedway Boulevard, Stop C1400, Austin, TX 78712, USA}

\author{Gabriel A. Hoerning\,\orcidlink{0000-0002-8677-6656}}
\affiliation{Jodrell Bank Centre for Astrophysics, Department of Physics \& Astronomy, The University of Manchester, Oxford Road, Manchester, M13 9PL, UK}

\author{Junhan Kim\,\orcidlink{0000-0002-4274-9373}}
\affiliation{Department of Physics, Korea Advanced Institute of Science and Technology (KAIST), 291 Daehak-ro, Yuseong-gu, Daejeon 34141, Republic of Korea}

\author{MinSu Ko\,\orcidlink{0009-0004-6688-0175}}
\affiliation{Department of Physics, Korea Advanced Institute of Science and Technology (KAIST), 291 Daehak-ro, Yuseong-gu, Daejeon 34141, Republic of Korea}

\author{Maja {Lujan Niemeyer}\,\orcidlink{0000-0002-6907-8370}}
\affiliation{Department of Physics and Astronomy, University of British Columbia, Vancouver, BC, Canada}
\affiliation{Canadian Institute for Theoretical Astrophysics, University of Toronto, 60 St. George Street, Toronto, ON M5S 3H8, Canada}

\author{Jonas G. S. Lunde\,\orcidlink{0000-0002-7091-8779}}
\affiliation{Institute of Theoretical Astrophysics, University of Oslo, P.O. Box 1029 Blindern, N-0315 Oslo, Norway}

\author{Samuel R.~Mason\,\orcidlink{0009-0001-1267-952X}}
\affiliation{Department of Physics, University of Miami, 1320 Campo Sano Avenue, Coral Gables, FL 33146, USA}

\author{Erin {Mentuch Cooper}\,\orcidlink{0000-0002-2307-0146}}
\affiliation{Department of Astronomy, The University of Texas at Austin, 2515 Speedway Boulevard, Austin, TX 78712, USA}
\affiliation{FirstPrinciples Foundation, 181 Bay Street, Toronto, ON M5J 2T3, Canada}

\author{Jens C.~Niemeyer\,\orcidlink{0000-0002-3063-4325}}
\affiliation{Institute for Astrophysics and Geophysics, University of G\"ottingen, G\"ottingen, Germany}

\author{Donald P.~Schneider\,\orcidlink{0000-0001-7240-7449}}
\affiliation{Department of Astronomy \& Astrophysics, The Pennsylvania State University, University Park, PA 16802, USA}
\affiliation{Institute for Gravitation and the Cosmos, The Pennsylvania State University, University Park, PA 16802, USA}

\author{Samuel A.~Valentine\,\orcidlink{0009-0008-0658-0321}}
\affiliation{Department of Physics, Southern Methodist University, Dallas, TX 75275, USA}

\author{Ingunn Katherine Wehus\,\orcidlink{0000-0003-3821-7275}}
\affiliation{Institute of Theoretical Astrophysics, University of Oslo, P.O. Box 1029 Blindern, N-0315 Oslo, Norway}

\collaboration{COMAP and HETDEX Collaborations}

\begin{abstract}
One potential solution to the mystery of dark matter's nature is the axion, an ultra-light, long-lived particle which can decay directly into two photons via the axion-photon coupling. For the first time, we use line intensity mapping (LIM) to test observationally for radiative decay from axion dark matter. We search for radiation with the LIM experiment COMAP, using the HETDEX and DESI galaxy catalogues as tracers of extragalactic dark matter overdensities within the COMAP volume and stacking on the positions of these tracer catalogues. We probe rest frequencies from $88-150\,\mathrm{GHz}$ at $2.4<z<3.4$ (the COMAP redshift range of interest), corresponding to axion masses $0.73-1.25\,\mathrm{meV}$. We find no evidence for dark matter decay. In our most sensitive frequency range ($m_a = 0.8-0.9\,{\rm meV}$), we place an average upper limit on the axion decay rate $\Gamma < 3.8\times10^{-29}\,\mathrm{s^{-1}}$. Across the mass range accessible with COMAP, this result is the deepest available observational constraint on radiative dark matter decay directly measured from dark matter itself, as opposed to from other potential axion interactions such as with magnetic fields. The limit on $\Gamma$ corresponds to a constraint on the axion-photon coupling constant $|g_{a\gamma \gamma}| <  9.0\times 10^{-8}\,\mathrm{GeV^{-1}}$ in the same bin. This result suggests that stacking of LIM data on the positions of galaxy surveys will be an effective technique for searching for dark-matter decay, especially at lower redshifts and higher frequencies.

\end{abstract}

\maketitle

\section{Introduction} \label{sec:intro}

Despite the overwhelming evidence for its existence, the dark matter (DM) that represents nearly 30\% \citep[e.g.][]{planck2020_cosmoparams} of our universe remains a mystery, with a large family of potential explanations all equally viable. Axions are a potential DM model arising out of a solution to the strong CP (charge-parity) problem in quantum chromodynamics (QCD) in which a new anomalous symmetry is spontaneously broken at a characteristic Peccei-Quinn scale, with QCD effects generating the axion potential at low energies \citep{pecceiquinn1977a, pecceiquinn1977b, weinberg1977, wilczek1977}. Axions are ultra-light, long-lived particles which can interact with standard-model particles. In particular, QCD axions of mass $m_a$ decay directly to two photons \citep[e.g.][]{cadamuro2012_cosmobounds}, each with frequency $\nu_a = m_ac^2/(4\pi\hbar)$. A broader family of axion-like particle (ALP) models allows for more variable coupling between axions and photons, but still results in photons produced from axion decay. Axions are thus well-motivated candidates for DM, with clear mechanisms for how to generate the correct abundance today \citep{abbottsikivie1983, preskill1983_axioncosmology, dine1983_axionbounds}, and obvious astrophysical signatures.

Indeed, many astrophysical searches for axion DM have already been reported (see, e.g.~\cite{diluzio2017_axionwindow} or \cite{boddy2022J_snowmasswhitepaper} for reviews). Although these investigations take different forms, several are searches for otherwise-unexplained spectral line emission, whether arising from the Milky Way's DM halo \citep[e.g.][]{strigari2013_galacticDMsearches, Pinetti:2025owq, gemmell2026_jwstreanalysis, hainje2026_spherexMWalps}, the cosmic microwave background \citep[e.g.][]{Bolliet:2020ofj, Capozzi:2023xie, Goldstein:2024mfp} or other diffuse cosmic backgrounds \citep[e.g.][]{Kohri:2017ljt, Nakayama:2022jza, Carenza:2023qxh, janish2025_jwstCIBaxions}, or from known DM overdensities such as in the halos of galaxies or galaxy clusters \citep[e.g.][]{Wang:2023imi, Todarello:2024qci}. The full extent of the potential axion parameter space is functionally unconstrained in mass (although with preferred `windows' set by the phenomenology of the particle, e.g.~\cite{diluzio2017_axionwindow}), so searches for photon signatures of axion decay must span a broad range of wavelengths. 

One emerging technique which could be extremely well-suited to searches for photon signatures of axion decay is line intensity mapping (LIM), which is designed to map large cosmological volumes efficiently (see \cite{changlidz2026_LIM} for a review). Unlike traditional, resolved surveys of galaxies, LIM surveys treat the cosmological distribution of galaxies as a three-dimensional fluctuation field, and map this field both spatially and spectrally. In essence, LIM experiments are sensitive to all emission from a region without being subject to completeness issues. This capability makes LIM experiments ideal for searches for faint spectral-line emission, particularly from diffuse fields, and LIM has been put forward as an excellent technique for axion searches \citep{CREQUESARBINOWSKI2018_limdmsearch, bernal2021_limLORRI, bernal2022_limLORRI}.

Although typically designed for a known spectral-line signature of galaxy formation or evolution which is expected to dominate its observing band, such as carbon monoxide \citep[CO, e.g.][]{keating2015_copss1,cleary2021_comapoverview} or singly-ionized carbon \citep[\textsc{[Cii]}, e.g.][]{time2014_intro, viera2020_tim, ccatprime2023_overview, karkare2022_sptslim}, LIM experiments can be adapted to be spectral-line searches at any frequency by introducing a prior on the regions of the universe from which the signal is originating. This selection can be done through stacking or cross-correlations with existing surveys of galaxies, both techniques which are established within the LIM field \citep[e.g.][]{keenan2021_copssstack, dunne2024_ebossstacking, dunne2025_ebossdesi, chen2025_MeerKLASSstack, amiri2024_chimexcorr}. By varying the target rest frequency, one can search for spectral lines. This technique has the potential to be particularly effective at millimetre and sub-millimetre wavelengths, where it is otherwise difficult to probe large regions at high sensitivity.

In this work, we search for photon signatures of axion decay by stacking cm-wave data from the CO Mapping Array Project \citep[COMAP,][]{cleary2021_comapoverview} LIM experiment on the positions of galaxies from the Hobby-Eberly Telescope Dark Energy Experiment \citep[HETDEX,][]{gebhardt2021_hetdexoverview} and the Dark Energy Spectroscopic Instrument \citep[DESI,][]{desidr1_2025}. We describe the datasets in \S\ref{sec:comap} and \S\ref{sec:catalogues}, the methodology used to obtain constraints on the axion decays in \S\ref{sec:methods}, and present and discuss the results in \S\ref{sec:results}-\ref{sec:discussion}.  We use the nine-year WMAP cosmology (a $\Lambda$CDM model with $\Omega_\mathrm{m} = 0.286$, $\Omega_\Lambda = 0.714$, $\Omega_\mathrm{b} = 0.047$, and $H_0=100h\ \mathrm{km\ s^{-1}\ Mpc^{-1}}$ with $h=0.7$; \cite{Hinshaw_2013}) for consistency with other COMAP works, as well as the peak-patch simulations used to determine DM masses. All distances are presented as comoving quantities.

\section{COMAP}\label{sec:comap}

COMAP is a LIM experiment    designed to measure CO(1--0) emission from galaxies in the lead-up to the peak of cosmic star formation at $z\sim 2$ \citep{cleary2021_comapoverview}. In practice, this means that COMAP provides a highly-sensitive, low spatial-resolution (main beam $4.5'$) map of three cosmological fields (covering roughly 12\,deg$^2$ total) at frequencies ranging from 26 to 34\,GHz and a spectral resolution of 31.25\,MHz (thus mapping CO(1-0) emission from redshift 2.4 to 3.4). The coordinates of the three COMAP fields are given in Table \ref{tab:fieldlocations}. The areas were chosen to avoid bright sources of Galactic or extragalactic emission in the observed frequency range.

\begin{table}[ht!]
\centering
\caption{The locations of the three fields used in the COMAP Pathfinder survey.\label{tab:fieldlocations}}
\begin{tabular}{l|c|c}
\hline
\hline
Field & RA (J2000) & Dec (J2000) \\
\hline
Field 1& 01$^{\rm h}$ 41$^{\rm m}$ 44$.^{\rm s}$4 & 00$^\circ$ 00$'$ 00$.''$0 \\
Field 2& 11$^{\rm h}$ 20$^{\rm m}$ 00$.^{\rm s}$0 & 52$^\circ$ 30$'$ 00$.''$0 \\
Field 3& 15$^{\rm h}$ 04$^{\rm m}$ 00$.^{\rm s}$0 & 55$^\circ$ 00$'$ 00$.''$0 \\
\hline
\end{tabular}
\end{table}

The COMAP Pathfinder telescope is a 19-feed focal plane array that maps each field by scanning across it with constant-elevation scans \citep[][]{lamb2021_instrument}. The resulting time-ordered data undergo several filtering and calibration steps before being made into three-dimensional data-cubes using a simple binned mapmaker \citep{lunde2024_COMAPS2_PaperI}. For this work, we coadd the maps from each feed, and perform the analysis on the resulting data cubes. We make use of the COMAP Season 2 dataset in this work. These data are white-noise limited in each field \citep[][]{lunde2024_COMAPS2_PaperI}, with a per-voxel (three-dimensional pixel) root-mean-square (RMS) noise of $ 25-50\,\mu$K \citep{lunde2024_COMAPS2_PaperI}. The sensitivity varies considerably across each field due to the on-sky scanning strategy. For a full description of the COMAP data reduction and analysis process, see \cite{lunde2024_COMAPS2_PaperI} and \cite{stutzer2024_COMAPS2_PaperII}, as well as the Early Science references within \cite{cleary2021_comapoverview}.

\section{Galaxy Catalogues}\label{sec:catalogues}

In order to target DM overdensities at known redshifts within the LIM data from COMAP, we use two different galaxy surveys as reference catalogues. We coadd the COMAP data surrounding the three-dimensional positions of the objects in each of these catalogues.

\subsection{HETDEX}\label{sec:catalogues:hetdex}

HETDEX is a large, blind survey of Lyman-$\alpha$-emitting galaxies (LAEs), intended for constraining the dark energy equation of state \citep{gebhardt2021_hetdexoverview}. HETDEX has obtained over 1.5 million spectra of extragalactic sources, including Lyman-alpha and [O II]-emitting galaxies and AGN, in its first public data release \citep{mentuchcooper2025_pdr1}. HETDEX covers a redshift range of $1.9 < z < 3.5$, and a sky area of $540\, \deg^2$, of which roughly $8\,\deg^2$ overlaps with the COMAP sky coverage. Observations are performed with the Visual Integral-Field Replicable Unit Spectrograph (VIRUS, \citep{hill2021_hetdexvirus}) on the Hobby-Eberly Telescope \citep{hill2021_hetdexvirus, ramsey1998_het}, which covers an 18 arcminute diameter field sparsely, at a fill factor of roughly $1/4.5$. VIRUS has a spectral resolving power $750 < R < 950$, depending on the wavelength.

The bulk of the HETDEX data processing involves isolating sources of spectral line emission from the VIRUS data, and then identifying those sources as either an LAE or a contaminating line source, such as a low-redshift [\textsc{Oii}] emitter. This reduction process is described in detail in \cite{mentuchcooper2023_hetdexcatalogue} and \cite{davis2023_lineclassification}. The exact catalogue we use follows the choices established in \cite{mentuchcooper2025_pdr1}, with a few minor changes. We perform additional cuts to limit the catalogue to the COMAP fields and to the redshift range $2.4 < z < 3.4$ (the redshift range covered by our modelling, which is necessary for estimating the DM masses we probe). We include only objects classified by the HETDEX pipeline as LAEs. In order to include the maximum number of LAEs in this analysis, while simultaneously minimizing the false-positive fraction, we include all LAEs at S/N $\geq 4.8$ (the same cut used in \cite{mentuchcooper2025_pdr1}). We adopt the same threshold as \cite{mentuchcooper2025_pdr1} for the convolutional neural network classifier described in \cite{mukae2026_hetdexCNN}: we keep only objects with \verb|p_cnn| $\geq 0.5$. We additionally adopt the same random forest classifier threshold (\verb|p_conf| $\geq 0.5$), although we apply this criterion only to LAEs with S/N $\geq 5.5$, as this classifier underperforms for lower-significance detections.

\begin{figure}
    \centering
    \includegraphics[width=0.95\linewidth]{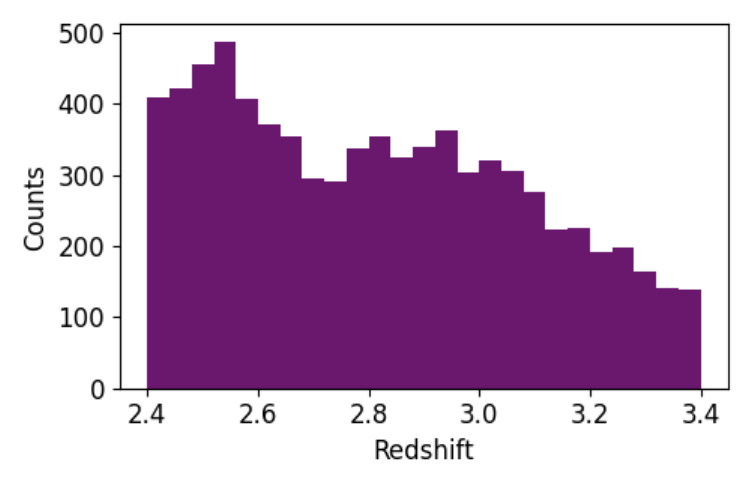}
    \caption{Redshift distribution of the HETDEX reference catalogue in the COMAP volume. Each bin corresponds to $\Delta z = 0.04$.}
    \label{fig:hetdex_redshifts}
\end{figure}

There are 6647 unique HETDEX objects contributing to the LAE line search. The mean redshift of the HETDEX objects in this range is 2.81; the full redshift distribution is shown in Figure \ref{fig:hetdex_redshifts}. As we are using the LAEs only as tracers of the underlying DM, we use only the three-dimensional positions of the detected LAEs, and do not incorporate any information about their flux, morphology, etc.

The primary sources of uncertainty in the three-dimensional positions of the LAEs are both in the spectral axis -- the uncertainty in the HETDEX redshifts, and the known systemic offset in the Ly$\alpha$ line due to its resonant radiative transfer. Uncertainties in the spatial position of the HETDEX galaxies are negligible (on the order of a few arcseconds, \cite{mentuchcooper2023_hetdexcatalogue}) compared to the $4.5'$ COMAP beam. We address the systemic Ly$\alpha$ offset by correcting each object in the HETDEX catalogue by 235\,\kms{} \citep[an offset value measured from HETDEX galaxies themselves][]{davis2023_hetdexstack} along the line of sight before performing any stacking. The uncertainty in the spectral position of the LAEs arises both from native HETDEX redshift uncertainty (46\,\kms{} in our redshift range \cite{davis2023_lineclassification}) and from scatter in the systemic Ly$\alpha$ offset (for which we adopt 86\,\kms{}, the standard deviation across galaxies used to measure the Ly$\alpha$ systemic offset in LAEs by ref.~\cite{shibuya2014_lyaoffset}). We sum these two quantities in quadrature to estimate a total uncertainty on the LAE redshifts of 98\,\kms{}. This uncertainty will attenuate the potential spectral-line signal in the stack \citep{dunne2025_stacktheory}, and we address this effect in our DM modelling (\S \ref{sec:methods:dm_mass}).

Finally, there is a significant fraction of false positive detections (primarily due to noise peaks being misidentified as LAEs) in the HETDEX catalogue. These false positives will attenuate potential signal by averaging regions of the universe that do not correspond to DM overdensities into the stack. With our choice of parameters for HETDEX catalogue generation, which matches the choices made in the HETDEX Public Data Release, we expect a false positive fraction $f_\mathrm{FP}$ of $0.2$ \citep[][]{mentuchcooper2025_pdr1}. As with the velocity uncertainty in the catalogue, we account for this effect in our modelling of the DM mass being probed (\S \ref{sec:methods:dm_mass}).


\subsection{DESI}\label{sec:catalogues:desi}

DESI is a multi-object spectrograph mounted on the 4 m Mayall Telescope at Kitt Peak National Observatory \citep{desidr1_2025}. Also intended for finding precise constraints on the equation of state for dark energy, DESI has obtained over 18 million optical spectra of extragalactic objects in its first data release (DR1). DR1 is subdivided into four primary target surveys: luminous red galaxies (LRGs), emission line galaxies (ELGs), quasars (QSOs), and bright galaxies (BGS). In this work, we limit ourselves to only the high-redshift QSOs, but in principle any of the DESI surveys could be used for a stacking-based blind spectral line search and we will do so in future work.

\begin{figure}
    \centering
    \includegraphics[width=0.95\linewidth]{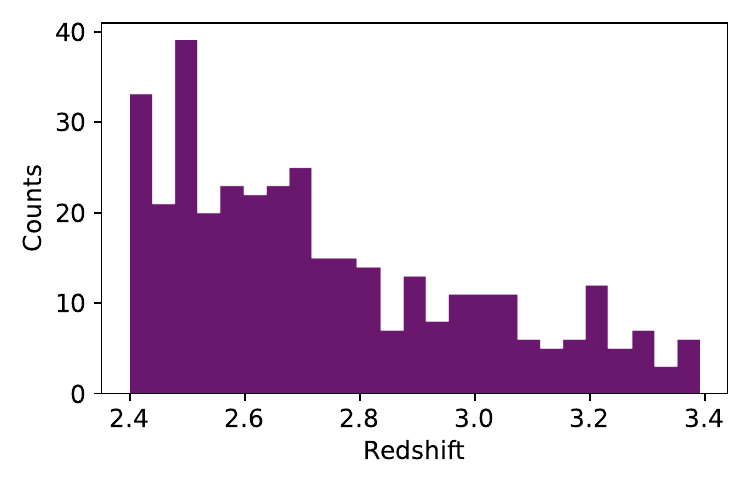}
    \caption{Redshift histogram of the DESI QSO reference catalogue in the COMAP volume. Each bin corresponds to $\Delta z = 0.04$.}
    \label{fig:desi_redshifts}
\end{figure}

We assemble a QSO catalogue from the DESI DR1 by first restricting to the three COMAP fields, and then to the redshift range $2.4 \leq z \leq 3.4$, to remain consistent with our modelling. There are 313 unique quasars included across the full line search spectrum, with a mean redshift of $2.62$. The redshift distribution of the resulting reference catalogue is shown in Figure \ref{fig:desi_redshifts}. The DESI catalogue does not suffer from false positive contamination to the same degree as the HETDEX catalogue, but the quasar redshifts are considerably more uncertain than the LAE redshifts. This is due to the large in- or outflows common in quasar systems, which can bias the optical lines with respect to the systemic velocity of the host galaxy (and thus the centre of mass of the DM halo, e.g.~\cite{banerji2017_quasaroffsets}). As with the LAE offset, we address two components of this uncertainty -- a systemic blueshift of 1100\,km\,s$^{-1}$, and an additional scatter in the spectral position of 1223\,\kms. Both of these quantities are derived from comparing optically-derived redshifts to CO redshifts for quasars at this redshift range \citep{dunne2024_ebossstacking}, and agree well with other estimates of the same quantity \citep{tytlerfan1992, orellana2011_submmqso_redshifts}. We address these redshift uncertainties in the same way as the corresponding LAE components, although we also widen the region of the spectral axis over which we integrate in order to account for the much larger QSO redshift uncertainty (\S\ref{sec:methods:dm_mass}).

\section{Methodology}\label{sec:methods}

\subsection{Stacking}\label{sec:methods:stacking}
In brief, we use the COMAP LIM data to measure the average line flux of the DESI and/or HETDEX objects emitted at a range of rest frequencies. At each rest frequency, we obtain the average line flux by performing a full three-dimensional stack of the LIM data on the positions of the catalogued objects \citep[e.g.][]{dunne2025_stacktheory}. We iterate over a range of rest frequencies in order to probe different axion masses in the meV range, thus generating a line-search spectrum.

More specifically, the stacking process for each rest frequency is as follows: a three-dimensional cutout of the LIM data cube is made around each catalogue object, centred on the object's sky position and observed frequency within COMAP (determined from the object's redshift and the specific rest frequency of interest). 
The cubelets corresponding to the full set of catalogued objects are averaged together using inverse-variance weighting, yielding a single three-dimensional stacked cubelet for the given rest frequency. The emission within a central spatial aperture of $N_{\text{spax}} \times N_{\text{spax}}$ spatial pixels (spaxels) is summed to obtain a one-dimensional stack spectrum for this rest frequency. We take $N_{\text{spax}} = 5$ (corresponding to $18\,{\rm cMpc}$) for each catalogue. The resulting spectrum is integrated across the central $N_{\text{chan}}$ spectral channels. For LAEs, we use $N_{\text{chan}} = 3$, while for QSOs, we use $N_{\text{chan}} = 7$, corresponding to $9\,\mathrm{cMpc}$ and $21\,\mathrm{cMpc}$, respectively. These $N_{\rm spax}$ and $N_{\rm chan}$ values were shown to maximize the sensitivity of a COMAP stack to diffuse spectral line emission $z\sim 3$ \cite{dunne2025_stacktheory}. The relative uncertainty of the average line flux is estimated from the voxel-level noise in the stack aperture, propagated through the stacking pipeline. This stack pipeline is described in more detail in \cite{dunne2024_ebossstacking} and \cite{dunne2025_stacktheory}. The result of the stack is an average line luminosity value associated with the catalogue objects at this rest frequency.

We then repeat the stack process across a spectrum of rest frequencies: $88-151\, \text{GHz}$, in order to search for spectral line emission at each rest frequency. The frequencies are chosen to correspond to the COMAP observed frequencies for galaxies which fall into the redshift range $2.4 < z < 3.4$, for which we can accurately simulate the mock catalogues (see \S\ref{sec:methods:dm_mass}). Galaxies outside this range are affected by significant redshift evolution, meaning that the size and extent of the DM fluctuations will be inaccurately described with our current simulation parameters. The stack parameter choices $N_\mathrm{spax}$, $N_\mathrm{chan}$, etc., are also optimized for galaxies in the redshift range $2.4<z<3.4$. This frequency range corresponds to a range of axion masses from $0.73-1.25\,\mathrm{meV}$, allowing constraints across a large parameter space.

 We adopt a step size of $0.1\, \text{GHz}$, allowing us to oversample the stack aperture in the spectral axis. Our sensitivity to a given spectral line is improved if the rest frequency we probe coincides directly with the spectral line, so oversampling is beneficial in this case. Due to this oversampling, there is a degree of correlation visible in the line search spectra.

\subsection{Stack uncertainty validation}\label{sec:validation}

Previously, when presenting uncertainties associated with a stack, we have determined those uncertainties through bootstrapping, i.e.~performing the same stack repeatedly on randomized catalogues and capturing the distribution of output line luminosity values. This method captures not only the inherent uncertainty due to noise in the map, but also naturally incorporates pixel-pixel covariance when determining the uncertainty in the stack for a given rest frequency, as well as any additional spread attributable to possible systematic errors in the LIM data. However, bootstrapping is computationally expensive (for the uncertainties to converge, bootstrapping requires performing $\mathcal{O}(10^3)$ stacks) for a given rest frequency, and would be much more expensive for this application, which requires scanning over rest frequencies. For the line-search spectra in this work we instead propagate map-level uncertainties through the stack pipeline and report these propagated uncertainties at each rest frequency.

The COMAP Season 2 data have been tested several times and found to be close to white noise in each case \citep[e.g.][]{lunde2024_COMAPS2_PaperI, dunne2025_ebossdesi}. Still, in order to ensure that these propagated uncertainties are correctly reflecting the full potential variation at each rest frequency, we cross-check the propagated uncertainties against bootstrapped uncertainties for a 1\,GHz chunk of the LAE line-search spectrum, from 100 to 101\,GHz. We follow the bootstrapping method outlined in \cite{dunne2025_ebossdesi}, where we use the actual COMAP data, but generate a random catalogue following the spatial distribution of the real galaxy catalogue for each bootstrapping realization. For the QSO stack, we add a random offset between 10 and 20 spatial pixels or channels to each axis of the actual catalogue coordinates (to avoid overlap with the actual stack aperture). For the LAE stack, we use HETDEX-generated random catalogues \citep{gebhardt2021_hetdexoverview}. In each case, we make sure the random catalogues have the same number of catalogue objects in each COMAP field as the actual data at each rest frequency. We perform 1000 bootstrap realizations at each of the 11 rest frequency values tested in this 1\,GHz chunk.

\begin{figure}
    \centering
    \includegraphics[width=0.99\linewidth]{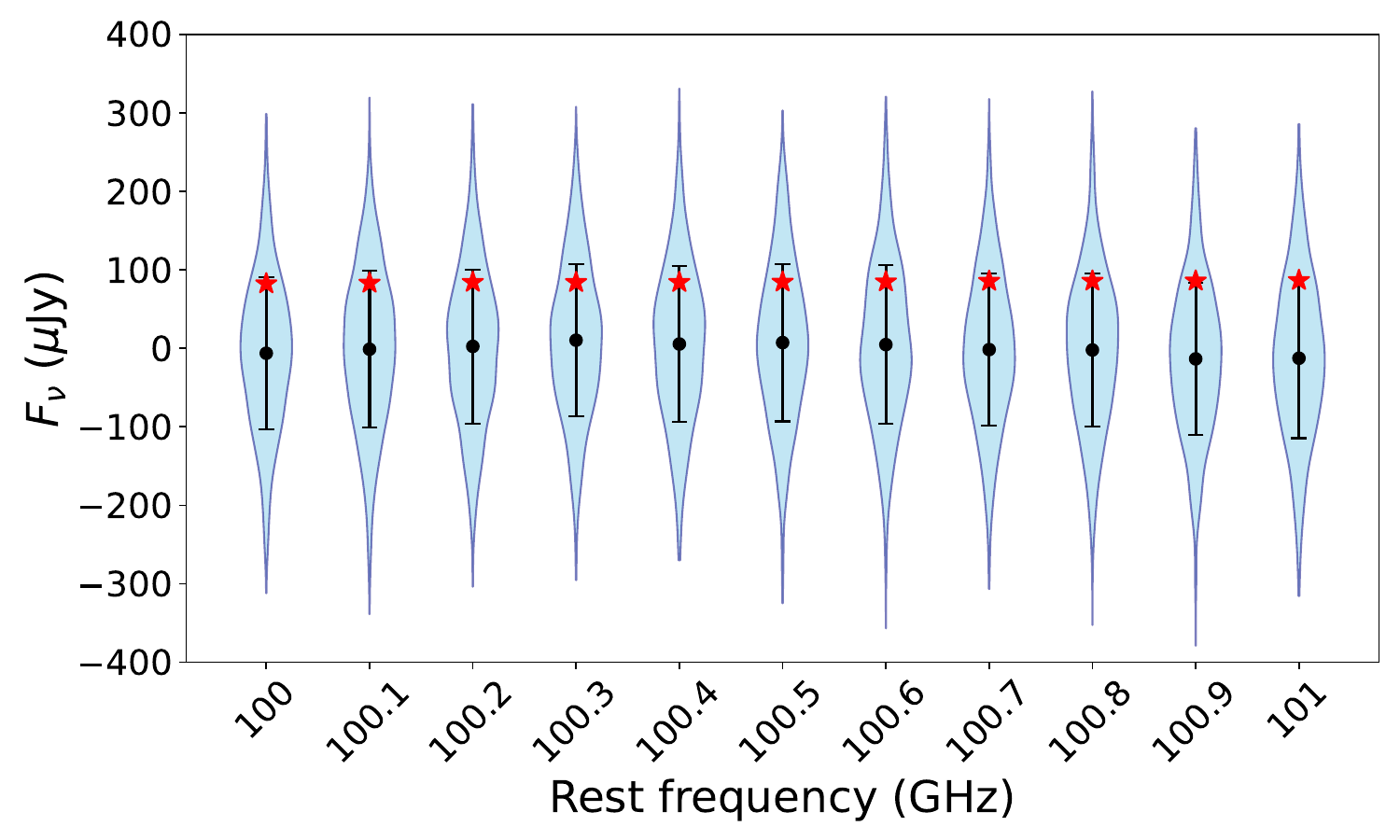}
    \includegraphics[width=0.99\linewidth]{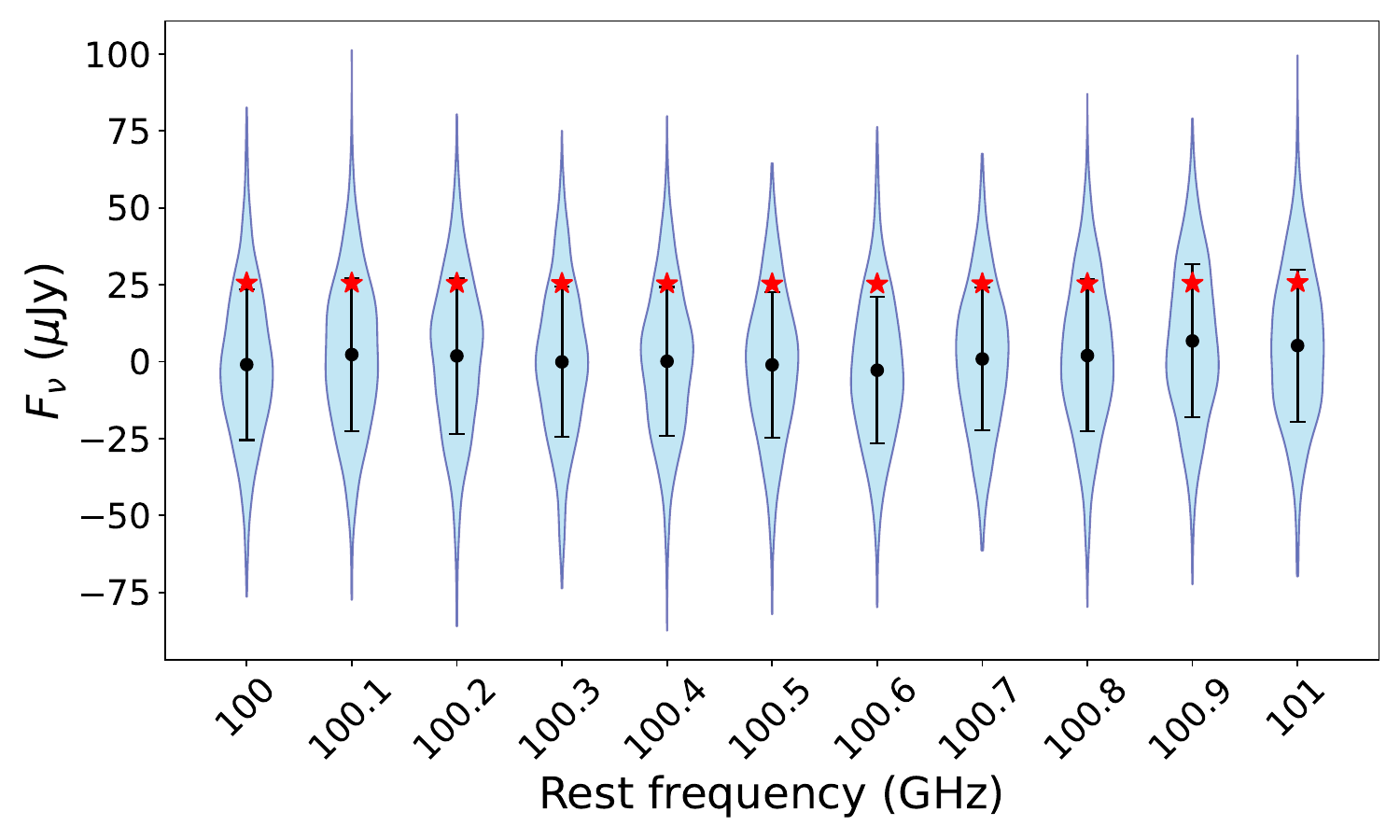}
    \caption{Comparison between bootstrapped and propagated uncertainties for the QSO stack (top) and for the LAE stack (bottom), in a $1\,\mathrm{GHz}$ region. The blue shaded regions show the full distribution of output $\langle L'_\mathrm{CO}\rangle$ values from the bootstraps in each channel, with the $1\sigma$ (68.2\%) region shown in black. The propagated uncertainty for the actual stack performed in each channel is shown with the red stars.}
    \label{fig:lae_qso_bootstrap_comparison}
\end{figure}

The propagated errors are displayed against the bootstrapped values in the 1 GHz range in Figure \ref{fig:lae_qso_bootstrap_comparison}. The propagated uncertainty values are roughly equivalent for the LAEs (on average 4.1\% larger than the bootstrapped uncertainties across the 11 samples in the 1 GHz range tested). For the QSOs, the propagated uncertainty values are on average 17\% larger. The larger uncertainties suggest that there is some small component of the total uncertainty in the stacks that is not accurately captured by the pure-white-noise assumption of the propagated uncertainties. This is likely due to low-level systematic error in the COMAP data that is well below the white noise in the autocorrelation analysis of \cite{lunde2024_COMAPS2_PaperI, stutzer2024_COMAPS2_PaperII}, but appears in the more-sensitive stacks. To correct for this effect going forward, we conservatively multiply the LAE (QSO) stack uncertainties by a factor of 1.041 (1.17). 


\subsection{Conversion into the axion-photon coupling constant}\label{sec:methods:gconversion}
We assume that all DM in the Universe is made of axions of a single mass $m_a$ which decay radiatively into photons. We account for two decay processes. First, we include spontaneous decay into two photons of equal energy (each with half of the particle's rest-mass energy $E_a$,  $E_a = m_a c^2 = 2h\nu_a$) at a decay rate $\Gamma$. Secondly, we include decays stimulated by cosmic microwave background (CMB) photons \citep[c.f.][]{caputo2018_dsphaxions, bernal2021_limLORRI} with phase-space distribution
\begin{equation}
    \mathcal{F}_\gamma = \frac{1}{e^{h\nu_a/k_\mathrm{B}T_{\rm CMB,z}} - 1}.
\end{equation}
At the redshift and axion masses we prove, $\mathcal{F}_\gamma \sim 1.7$, so stimulated decay is the dominant process. We ignore stimulated decays due to any other source of extragalactic or galactic background radiation, which could theoretically enhance the signal further. A mass $M_\mathrm{DM}$ of DM releases energy from these two decay processes at a rate $\frac{dE}{dt} = \frac{M_\mathrm{DM}}{m_a} E_a \Gamma(1+2\mathcal{F}_\gamma)$, at a rest frequency of $\nu_a = m_ac^2/(4\pi\hbar)$. Thus, at a given frequency the measured specific intensity $F_\nu = \frac{dE}{dt\,dA\, d\nu}$ becomes 
\begin{equation}\label{eq:fnu_to_gamma}
    F_\nu = \frac{\Omega_\mathrm{ap}E_a\Sigma_\mathrm{DM}\Gamma(1+2\mathcal{F}_\gamma)}{4\pi m_a\Delta\nu (1+z)^2},
\end{equation}
where $\Sigma_\mathrm{DM} = \int M_\mathrm{DM} V_\mathrm{ap}^{-1}\,ds$ is the surface density of DM in comoving units ($M_\mathrm{DM}$, divided by the aperture volume $V_\mathrm{ap}$ and integrated along the line of sight $ds$),  $\Omega_\mathrm{ap}$ is the solid angle subtended by the stack aperture on the sky, and $\Delta\nu$ is the observed bandwidth of the stack aperture. We describe the determination of $\Sigma_\mathrm{DM}$ in \S\ref{sec:methods:dm_mass} below. The factor of $(1+z)^{-2}$ arises from the redshifting of the photon energies and their arrival rates (the angular axes are expressed as comoving quantities). This equation is equivalent to that used by \cite{Wang:2023imi} for a similar analysis using DESI stacks, although we express quantities as comoving and account for the CMB-stimulated decay.

Before converting to $\Gamma$, we mask regions of the spectrum corresponding to known bright spectral lines in the galaxies' rest frame. These are HCN(1--0) at 88.63\,GHz, $^{13}$CO(1--0) at 110.20\,GHz, and $^{12}$CO(1--0) at 115.27\,GHz (with frequencies from \verb|Splatalogue|, \citep{remijan2007_splatalogue}). For each line, we mask a region of width $940\,{\rm km/s}$ ($2190\,{\rm km/s}$) in the LAE (QSO) spectrum around the central frequency -- this is the same size as the stack aperture (the size of which was chosen to contain a majority of the stack signal, \cite{dunne2025_stacktheory}) for each stack. 

We then obtain a limit on the axion-photon coupling constant \gagamma, from the limit on $\Gamma$ at each rest frequency,
\begin{equation}
    \Gamma = \frac{g_{a\gamma\gamma}^2m_a^3}{64\pi},
\end{equation}
where \gagamma\ is expressed in units of 1/GeV \citep[e.g.][]{balazs2022_globalcomsoconstraints}.

\subsection{Dark matter mass}\label{sec:methods:dm_mass}

The stack aperture is much larger than an individual DM halo, and biased by being centred around objects from a galaxy catalogue. The physical region it probes is also affected by observational effects, such as catalogue velocity uncertainties and false positives. As such, we obtain the average DM mass in the regions being stacked over using simulations designed for LIM. We stack dark-matter only simulations on the positions of simulated mock catalogues for both LAEs and QSOs. We base these simulations on the simulation pipeline described in \cite{dunne2025_stacktheory}, which is designed for LIM-galaxy catalogue joint analyses and is derived from peak-patch simulations \citep{bondmeyers1996_peakpatchsims, stein2019_peakpatchsims}. We alter this pipeline to output maps in terms of DM density rather than line luminosity or brightness temperature. From this underlying dark-matter simulation, two components are generated -- a three-dimensional DM fluctuation map with the same dimensions as the LIM data cube, and a mock galaxy catalogue.                                 

To generate the DM map, we begin by binning the DM mass of each peak-patch halo into a three-dimensional voxel grid matching the voxel dimensions of the actual COMAP data cubes. We then convolve this binned grid with a $4.5'$-FWHM Gaussian profile in each channel to simulate the COMAP instrumental beam. This value corresponds to a FWHM of roughly 8\,cMpc (2\,pMpc) at these redshifts. As the peak-patch simulation only captures DM which has been virialized into DM halos, we recapture the missing diffuse DM component by converting the convolved DM mass map into a fluctuation map, and then scaling this to the cosmic mean DM density in comoving units at the mean redshift of the HETDEX catalogue, $\bar{z}=2.81$,
\begin{equation}
    \rho_\mathrm{DM,total}(\mathbf{x}) = \frac{M_\mathrm{DM,vir}(\mathbf{x})}{\langle M_\mathrm{DM,vir}\rangle_\mathbf{x}} \frac{\rho_\mathrm{crit}(\bar{z})}{(1+z)^3}\left(\Omega_\mathrm{m}(\bar{z}) - \Omega_\mathrm{b}(\bar{z}) \right).
\end{equation}
As the voxel- and beam-level resolution of the COMAP data cube is limited, this strategy is functionally similar to extending the simulated DM halos past their virial radii to capture the diffuse DM component. Even the most massive halo in the map has an $R_\mathrm{vir} < 400\,\mathrm{pkpc}$, meaning its diameter is more than a factor of two less than the side length of a voxel, so accounting for the increased spatial extent of the DM halos does not meaningfully change the distribution of DM in the map. However, the fact that the peak-patch simulations only contain dark matter contained in halos biases their clustering properties; we account for this below.

We then subtract the mean from the density map across each spectral channel and in each spaxel (spatial pixel), to match a high-pass filtering step performed in the actual COMAP data reduction and bring the mass determination more in line with the COMAP transfer function. We generate three mock COMAP fields for each simulation realization. In each field, we apply the actual COMAP mask and RMS distribution to the DM cube. This ensures cosmological sample variance (which depends on the cosmic volume being surveyed) is accurately captured.

The mock galaxy catalogue is created by first assigning each simulated DM halo a luminosity (for the LAE catalogue this is a Ly$\alpha$ luminosity, for the quasars this is either a Ly$\alpha$ luminosity or a $g$-band magnitude). In each case, luminosities are assigned by abundance-matching an empirical luminosity function to the DM halo mass function. For our default models we assume a \cite{schechter1976} luminosity function,
\begin{equation}
    \frac{dn}{dL} = \frac{\phi^*}{L^*} \left( \frac{L}{L^*} \right)^\alpha e^{-L / L^*},
\end{equation}
where $L^*$ is the characteristic (`knee') luminosity, $\phi^*$ is the normalization density, and $\alpha$ is the faint-end power-law slope. For LAEs, we adapt the \cite{ouchi2020ARA&A_lya_lumfunc_review} Ly$\alpha$ luminosity function at $z \approx 3.1$ as our default Schechter parameters. For QSOs, we use the quasar Ly$\alpha$ luminosity function from the Physics of the Accelerating Universe \citep[PAUS;][]{torralba-torregrosa2024_quasarlyalumfunc} at $z \approx 3$, as default. The Schechter parameters for each galaxy type are given in Table \ref{tab:luminosityfunctionparams}. We then generate a mock galaxy catalogue using these luminosity values by applying an observational cut (removing from the catalogue all halos below a certain observable cutoff luminosity, $L^\mathrm{cut}$, which would be too faint to be observed by the instrument we are simulating), and selecting $N_\mathrm{obj}$ halos from the resulting catalogue. We determine $N_\mathrm{obj}$ using the number of catalogue objects included in the real stack for each catalogue at 115.3\,GHz. 

\begin{table}[ht!]
\centering
\caption{Schechter parameters used in generating mock galaxy catalogues. LAE parameters are from \cite{ouchi2020ARA&A_lya_lumfunc_review} and QSO parameters are from \cite{torralba-torregrosa2024_quasarlyalumfunc}.\label{tab:luminosityfunctionparams}}
\begin{tabular}{ccc}
\hline
\hline
& LAEs & QSOs \\ 
\hline
$L^*$ & $8.49 \times 10^{42}\, \mathrm{erg\, s^{-1}}$ & $9.77 \times 10^{44}\, \mathrm{erg\, s^{-1}}$ \\
$\phi^*$ & $3.9 \times 10^{-4}\, \mathrm{cMpc^{-3}}$ & $1.9 \times 10^{-7}\, \mathrm{cMpc^{-3}}$ \\
$\alpha$ & $-1.8$ & $-1.34$ \\ 
\hline
\end{tabular}
\end{table}

We account for two potential factors in the catalogues which could attenuate potential signal: the velocity uncertainty in the redshift determinations for both catalogues, and the false positive detections in the HETDEX catalogues. In both cases, the attenuation of potential signal is caused by displacement of the measured 3D positions of the catalogue objects from their true locations within matter overdensities \citep[see][]{dunne2025_stacktheory}. This approach is functionally the same as decreasing the DM mass contained within the stack aperture, so we account for sources of attenuation by applying these same displacement effects to the DM mass calculation. We take the random redshift uncertainties in the HETDEX and DESI catalogues to be $98\,\mathrm{km\,s^{-1}}$ and $1223\,\mathrm{km\,s^{-1}}$, respectively (\S\ref{sec:catalogues}). These are accounted for by randomly scattering the positions of the simulated catalogue objects by values pulled from a Gaussian distribution with standard deviation equal to the redshift uncertainty. This yields a factor of 1.02 (1.56) suppression of the probed DM mass for the HETDEX (DESI) catalogues, respectively. It affects the scatter between realizations negligibly -- for the HETDEX catalogue, it is decreased by $0.9\%$, and for the DESI catalogue, it is increased by $2.4\%$.

Additionally, the HETDEX catalogue contains an estimated 20\% false positive detections (see \S\ref{sec:catalogues:hetdex}), which will average random locations within the COMAP volume into the stack (rather than the expected overdensities within which LAEs are contained). We account for false positives by replacing a fraction $f_\mathrm{FP}$ of the simulated catalogue with randomly-generated 3D positions. This contamination suppresses the measured DM mass by a factor of 1.22.

For each of the two catalogues, we generate 50 simulation realizations, each encompassing the three COMAP fields. We then stack the DM cube on the positions of the objects in the mock galaxy catalogue, following the procedure described in \S\ref{sec:methods:stacking}. We stack on only a single rest frequency value (at 115.3\,GHz), rather than performing the full spectral line search, and extrapolate this value to each rest frequency. We average across the 50 realizations to obtain the average DM mass being probed by the stacks, and take the standard deviation across realizations to be the sample variance. Finally, we divide the mass results by the halo bias, $b_{\rm h}=2.96$, of the peak-patch DM simulations, to correct for the additional clustering incurred by tracing DM halos only. 

The average DM mass is $M_\mathrm{DM} = (3.2\pm0.3)\times10^{13}\,\mathrm{M_\odot}$ for the HETDEX-like catalogue and $M_\mathrm{DM} = (1.1\pm0.3)\times10^{14}\,\mathrm{M_\odot}$ for the DESI-like QSO catalogue. Dividing by the area of the stack aperture in the two perpendicular axes (331\,cMpc$^2$ at 115.3\,GHz) yields a comoving DM surface density \sigmadm\ of $(2.0\pm0.2)\times10^{-5}\,\mathrm{g\,cm^{-2}}$ for the HETDEX-like catalogue and $(6.7\pm2.0)\times10^{-5}\,\mathrm{g\,cm^{-2}}$ for the DESI QSO-like catalogue. 

The use of simulations to determine the average DM mass being probed does introduce a model-dependence to our determined limits on $\Gamma$ and \gagamma, as different prescriptions for assigning luminosities to halo masses may result in differently-biased catalogues, and thus different values for the average DM surface density. We test two other LAE models, based on the luminosity functions determined in \cite{zhang2021_hetdexfirstscience} and \cite{umeda2025_silverrushlumfunc}; the \sigmadm\ value varies by 9-11\% depending on the model chosen. Similarly, there is a 22\% offset using the quasar luminosity function from \cite{palanquedelabrouille2016_ebosslumfunc}. We take the maximum model-based offset for each galaxy type, and treat these as additional sources of uncertainty on the DM mass probed (i.e.,~we scale $\sigma_M$ by these values). 

\subsection{Variance due to CO line emission}
Finally, we correct for the fact that signal from any potential axion line could lie on top of other interloper signal. The COMAP data reduction pipeline rejects continuum emission to a high degree of significance \citep{lunde2024_COMAPS2_PaperI}, so the main sources of contamination will be LIM signal from other spectral lines redshifted into the same frequency range. This is a separate effect from the presence of known strong emission lines in the spectra of the galaxies actually included in the stack, which is addressed in \S\ref{sec:methods:gconversion}. 

At observed frequencies around 30\,GHz, interloper contamination will be dominated by CO(1--0) emission from $z\sim 3$, the target signal of COMAP. Because the continuum (monopole) signal is rejected by the COMAP data reduction pipeline, the effect of this contamination is to add variance to any potential axion detection (as different catalogue objects in the stack fall on or away from overdensities in the CO signal). The variance is dependent on the ratio of the mean luminosities of the CO and axion lines, as well as the shot power in each model and the number of objects being stacked.

We do not have a confident measurement of the mean luminosity or the shot power of either the CO line at $2.4 < z< 3.4$ or any axion line emission, making calculation of the ratio difficult. We adopt the \cite{chung2024_COMAPS2_PaperIII} `UM+COLDz+COPSS' model (which we also refer to as the COMAP fiducial model) for the CO emission. We assume the axion mean luminosity is exactly at the level of the upper limit obtained in our most sensitive frequency channel before interloper correction. This approach yields a CO-to-axion mean luminosity ratio of $\langle L'_\mathrm{CO}\rangle/\langle L'_\mathrm{ax}\rangle = 3.3$. We generate 99 different realizations of simulated LIM datacubes with interloper emission at $3.3\times$ the target luminosity, following \cite{dunne2025_stacktheory}, as well as copies of the simulated datacubes with no interloper emission.

Because the increase in variance due to the interlopers depends heavily on the number of objects being stacked, $N_\mathrm{obj}$, we stack on each realization multiple times, varying $N_\mathrm{obj}$. We use five logarithmically-spaced steps between 10 and 10,000 objects. We then take the standard deviation between each stack realization with interloper emission at a given $N_\mathrm{obj}$, and compare it to the standard deviation between realizations with no interloper emission at the same $N_\mathrm{obj}$. We define $d_{\mathrm{LI}, N}$ as the increase in standard deviation due to the interlopers at a given $N_\mathrm{obj}$, or $d_{\mathrm{LI},N} = \sigma_{L,\mathrm{interlopers}} / \sigma_{L,\mathrm{no\ interlopers}}$. The correction ranges from $d_{\mathrm{LI},10}= 3.5$ to $d_{\mathrm{LI},10,000}=2.2$. To generate the exact $d_\mathrm{LI}$ for each rest frequency we search, we interpolate between the different $N_\mathrm{obj}$ bins. This factor should be independent of the volume or dark matter mass actually being probed, as foregrounds are coming from large-scale structure at different redshifts. We multiply it into the uncertainty on the specific intensity at each rest frequency.

\section{Results}\label{sec:results}

\begin{figure*}[ht!]
    \centering
    \includegraphics[width=0.9\linewidth]{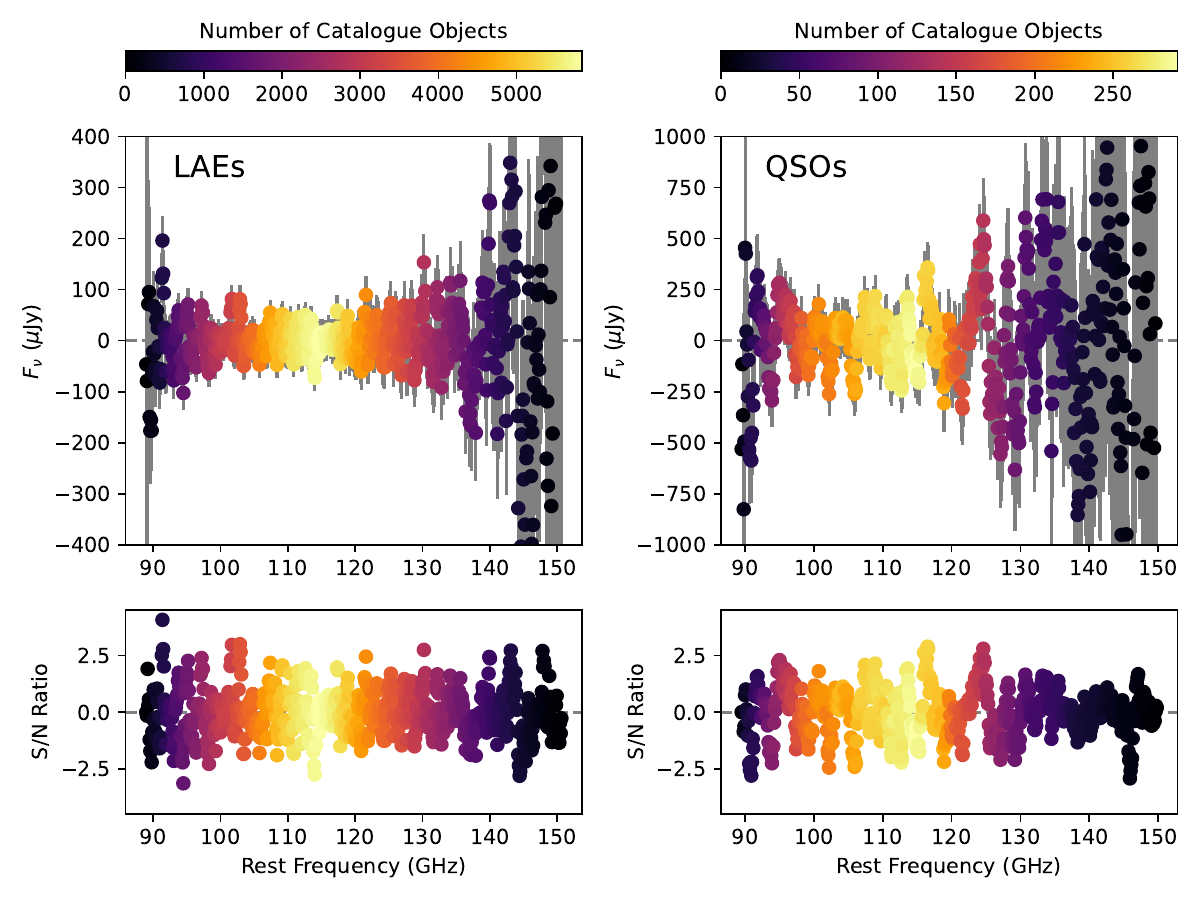}
    \caption{Line search spectra for the HETDEX LAE catalogue (left) and the DESI QSO catalogue (right). Points are coloured by the number of catalogue objects available. The S/N ratio for each point is shown in the bottom set of panels. There is no evidence for spectral line emission in either catalogue.}
    \label{fig:hetdex_desi_flux_spectrum}
\end{figure*}

\begin{figure}
    \centering
    \includegraphics[width=0.95\linewidth]{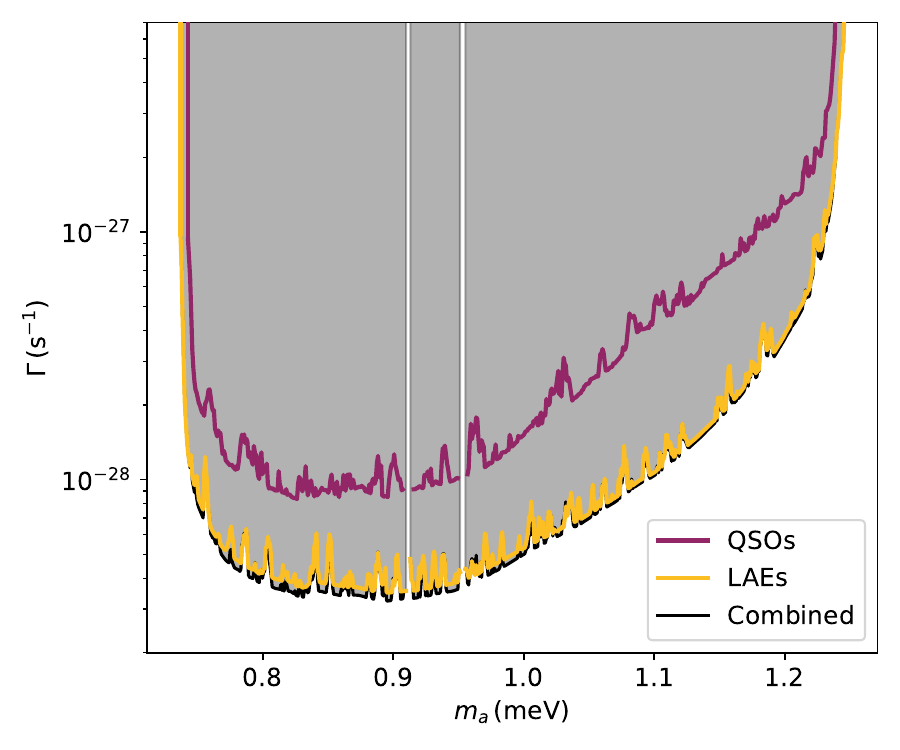}
    \caption{Limits on the decay rate of DM axions from COMAP stacking. Limits from the DESI QSO catalogue alone are shown in purple, the HETDEX LAE catalogue alone are shown in orange, and the combined constraints from both catalogues are shown in black. Masked regions correspond to known strong spectral lines in galaxy spectra, masked here for completeness. }
    \label{fig:gamma_limits}
\end{figure}

The line search spectra for each galaxy catalogue are displayed in Figure \ref{fig:hetdex_desi_flux_spectrum}, with their associated S/N values. In both cases, the spectra are consistent with white noise -- we do not detect any unexplained spectral line emission (or indeed, any of the known molecular lines in this rest frequency range). As described in \S\ref{sec:methods:stacking}, the step size used for our search is less than the size of the frequency aperture we integrate across to obtain the stack values, so adjacent points are not statistically independent. This aperture is $93.75\,\mathrm{MHz}$ ($218.8\,\mathrm{MHz}$) in observed frequency space, corresponding to a rest-frame frequency width of roughly $0.35\,\mathrm{GHz}$ ($0.83\,\mathrm{GHz}$) for the LAE (QSO) sample. There are therefore $N_{\rm indep} = 171\, (72)$ independent measurements possible within our frequency range. We determine $p$-values in each individual bin (assuming normally-distributed error bars), and apply the Bonferroni correction \citep[e.g.][]{dunn1961multiple} to correct for the look-elsewhere effect, multiplying $p$ by $N_{\rm indep}$ to determine the likelihood each bin's value corresponds to a detection. The smallest corrected $p$-value we find for a spectral line in either stack is $p \leq 0.008$, corresponding to roughly $2.6\sigma$. At the most sensitive rest frequency values (between $0.8-0.9\,\mathrm{meV}$, or $96.8-108.8\,{\rm GHz}$ for both catalogues), the average uncertainty on the flux density at each rest frequency is $33\,\mu{\rm Jy}$ for the LAE catalogue and $58\,\mu{\rm Jy}$ for the QSO catalogue.

\begin{figure*}[ht!]
    \centering
    \includegraphics[width=0.95\linewidth]{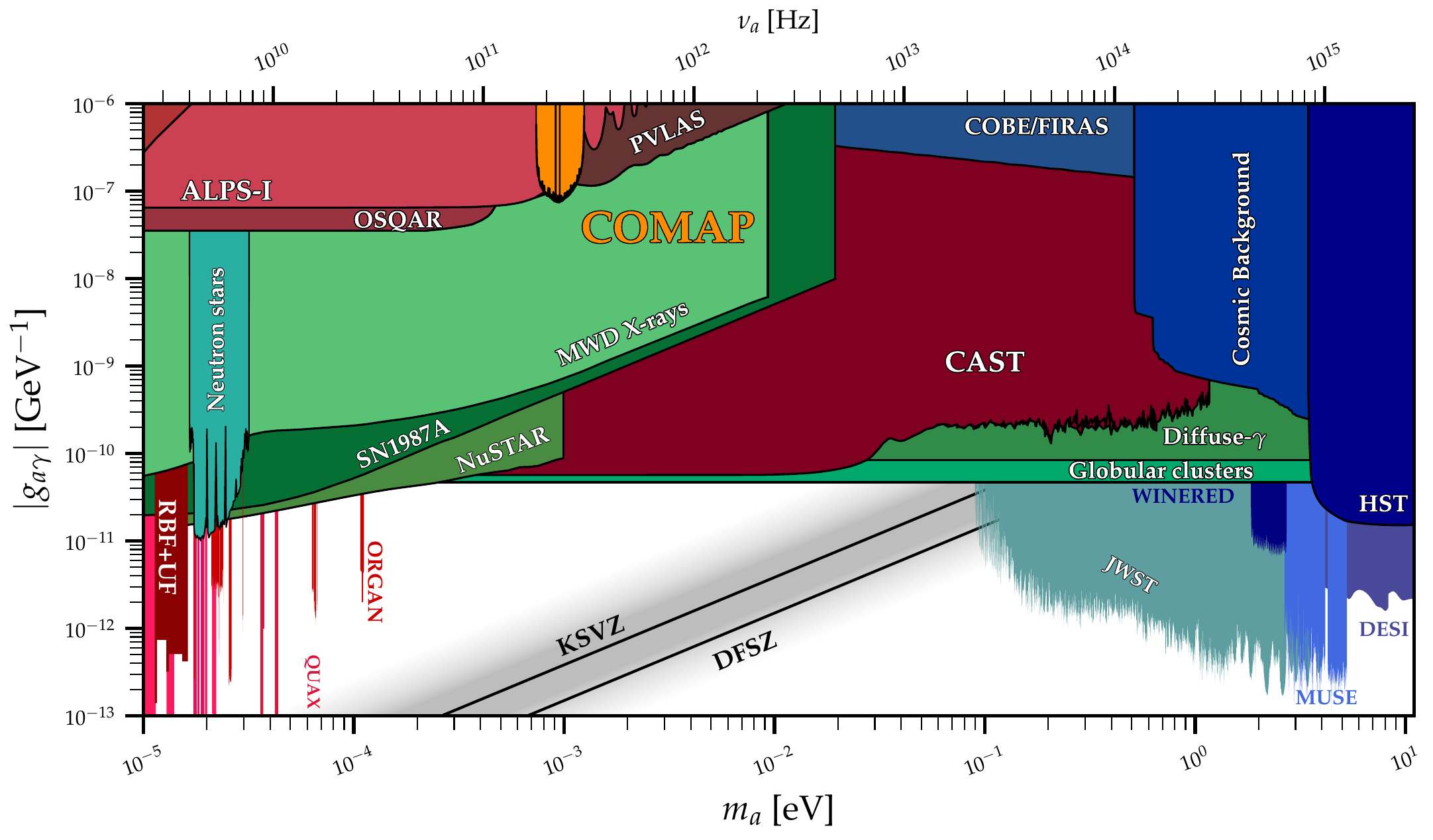}
    \caption{The COMAP constraint (in orange) on the axion-photon coupling constant \gagamma\ in comparison with other existing constraints. The black lines and corresponding grey shaded regions are the two model predictions from \cite{kim1979_ksvz, shifman1980_ksvz} and \cite{dine1981_dfsz, zhitnitskii1980_dfsz}. We use the \texttt{AxionLimits} package \citep{AxionLimits} to compile and plot constraints. The full set of references is listed therein. We note that a recent reanalysis \citep{gemmell2026_jwstreanalysis} has suggested the JWST limit from ref.~\citep{Pinetti:2025owq} should be revised upwards; we show the original, more constraining limit here.}
    \label{fig:axion_coupling_limits}
\end{figure*}

We convert these flux limits into limits on the two-photon axion decay rate from DM ($\Gamma$) at each rest frequency by propagating through both the uncertainty on the measured value of $F_\nu$ from the COMAP data and the uncertainty on \sigmadm\ (\S\ref{sec:methods:dm_mass}), which comes from cosmological sample variance and the various sources of signal attenuation described in \S\ref{sec:catalogues} and \S\ref{sec:methods:dm_mass}. These limits are shown in Figure \ref{fig:gamma_limits}. Averaged across the same highest-sensitivity range ($m_a \sim 0.85\,\mathrm{meV}$), we obtain 95\% upper limits of $\Gamma < 4.1\times10^{-29}\,\mathrm{s^{-1}}$ for the LAE catalogue and $\Gamma < 9.5\times10^{-29}\,\mathrm{s^{-1}}$ for the quasars. While the limit from the quasar catalogue is probing a higher DM surface density (due to the higher bias of the quasars), the LAE catalogue provides a limit that is slightly more constraining. This difference is because there are more than an order of magnitude more objects in the HETDEX catalogue than the DESI QSO catalogue, which decreases the uncertainty on the input line flux measurements considerably. Our most constraining limit is produced by combining the two catalogues' constraints. We average the two $\Gamma$ measurements together using inverse-variance weighting. Using the combined measurements, we obtain an upper limit on the axion decay rate of $3.8\times10^{-29}\,\mathrm{s^{-1}}$, or a particle half-life of $\tau\equiv \frac{\ln(2)}{\Gamma} \geq 1.9\times10^{28}\,\mathrm{s}$. A particle with a half-life equivalent to the age of the Universe would have a decay rate $\sim1.6\times10^{-18}\,\mathrm{s^{-1}}$, so this result implies that only one particle in of order $10^{11}$ would have decayed in the lifetime of the observable Universe.

Finally, we convert these limits into direct limits on the axion-photon coupling constant, \gagamma. At the most sensitive frequencies, we obtain 95\% upper limits of $|g_{a\gamma \gamma}| \leq  9.0\times 10^{-8}\,\mathrm{GeV^{-1}}$ using the combined limits from the two catalogues. The full COMAP limit as a function of axion mass is shown in Figure \ref{fig:axion_coupling_limits}.

\section{Discussion}\label{sec:discussion}

We present a novel technique for testing axions as a DM candidate at high redshift, searching for two-photon decay from DM overdensities by stacking LIM data on the positions of known galaxies. This investigation is the first observational constraint on axion DM from a LIM experiment. We find no evidence for spectral line emission at the level of the COMAP sensitivity, placing an upper limit on the axion decay rate of $\Gamma \leq 3.8\times10^{-29}\,\mathrm{s^{-1}}$ at axion masses $\sim 1\,\mathrm{meV}$. This technique is similar to the searches for dark-matter decay performed by stacking galaxy spectra using HST, JWST, DESI, or the VLT \citep[e.g.][]{Todarello:2023hdk, Todarello:2024qci, saha2025_jwstaxionsearch, Wang:2023imi, Grin:2006aw, Regis:2020fhw}, although these searches tend to be limited to the infrared through ultraviolet part of the electromagnetic spectrum. In the meV mass range, our study is the tightest constraint available on radiative DM decay. We are also able to extend the axion search to higher redshifts than have been probed with any method other than the CMB.


The COMAP limit on $\Gamma$ corresponds to a constraint on the axion-photon coupling constant of $|g_{a\gamma \gamma}| <  9.0\times 10^{-8}\,\mathrm{GeV^{-1}}$, assuming all DM is made of axions which undergo two-photon decay. We show this constraint in Figure \ref{fig:axion_coupling_limits} in comparison with other limits obtained using a wide variety of different techniques \citep[see][and the included references]{AxionLimits}. The axion mass range that we probe is a common target since it is the range in which QCD axions that freeze out post-inflation can explain the Universe's current DM content \citep[e.g.][]{borsanyi2016_postinflationaxions}. In the meV mass range, the state-of-the-art limits are from analysing stellar populations in globular clusters \citep[][]{dolan2022_globularclusters} and from the CERN Axion Solar Telescope \citep[CAST,][]{CAST:2007jps,CAST:2017uph,CAST:2020rlf,CAST:2024eil}. Other strong limits in this mass range include the limits from \cite{Manzari:2024jns} who search for a gamma-ray signature due to axions formed in the progenitor star of SN 1987A, and \cite{Dessert:2021bkv} who use \textit{Chandra} to search for ALPs formed in the core of a magnetic white dwarf and converted to x-rays in its magnetosphere, as well as \cite{Ruz:2024gkl}, who use NuSTAR to search for axions converted similarly in the magnetosphere of the Sun. None of these constraints, however, are directly searching for radiative decay from DM itself. With this condition, the most comparable constraints at $\sim {\rm meV}$ axion masses are the CMB-based ones from ref.~\cite{Bolliet:2020ofj}. Our COMAP-based limit is the deepest direct constraint in this mass range on axions as a DM candidate.

As a technique for constraining \gagamma, stacking LIM data on high-redshift galaxy catalogues is not particularly sensitive. It is unlikely that COMAP will be able to produce a unique constraint with the experimental parameters in this work -- following the radiometer equation, the line flux sensitivity $\sigma_{F_\nu}$ scales with integration time $t_\mathrm{obs}$ as $\sigma_{F_\nu} \propto (t_\mathrm{obs})^{-1/2}$, so \gagamma\ scales with integration time as $\sigma_{g_{a\gamma \gamma}} \propto t_\mathrm{obs}^{-1/4}$. This weak $t^{-1/4}$ scaling also applies to the other obvious way to improve the sensitivity of a stack, which is increasing the number of objects in the galaxy catalogue, $N_\mathrm{obj}$. To produce a limit on \gagamma\ which improves on that from the globular clusters, this stack would require the product $(t_\mathrm{obs}N_\mathrm{obj})$ to improve by a factor of roughly $10^{13}$. 

An obvious direction for future work is to perform the same analysis on lower-redshift galaxy catalogues. These will provide a sensitivity improvement in two immediate ways: the effect of cosmological surface brightness dimming will be considerably lessened (although this is somewhat offset by the lower rest frequencies being probed resulting in smaller axion masses -- Equation \ref{eq:fnu_to_gamma} is also proportional to $\nu_\mathrm{a}^3$ through $m_\mathrm{a}$ and $E_\mathrm{a}$), and galaxy catalogues are more common and more complete at these redshifts than at $z\sim 3$, so $N_\mathrm{obj}$ will increase. Using the lower-redshift DESI catalogues and the \textsc{[Oii]} emitters from HETDEX as reference catalogues for a COMAP stack, these two factors will likely improve the \gagamma\ limit by more than a factor of four. The value of $\Sigma_\mathrm{DM}$ will also likely increase (also improving the \gagamma\ limit) in the lower-redshift Universe, which is more highly clustered. The degree to which $\Sigma_\mathrm{DM}$ will increase is beyond the scope of this work. For the same reasons, LIM experiments targeting higher-frequency spectral lines and lower redshifts, such as TIM \citep{viera2020_tim}, SPT-SLIM \citep{karkare2022_sptslim}, SPHEREx \citep{dore2014_spherexintro}, or HETDEX itself \citep{lujanniemeyer2026_hetdexlim} will likely provide the best stacking-based LIM constraints on \gagamma.

Finally, other strategies have been proposed for providing constraints on radiative axion decay by searching for interloper emission in LIM data. Ref.~\cite{bernal2021_limLORRI} suggests searching for (extragalactic) radiative decay from axions using power spectrum projection effects or the shape of the voxel intensity distribution (VID). The authors show forecasts for an earlier version of COMAP with the same field sizes but 6000 hours of observations (compared to the nearly 18\,000 used here), and find forecast 95\% upper limits on $\Gamma$ from the COMAP power spectrum and VID that are $\sim 10^{-28}\,\mathrm{s^{-1}}$ at $1\,{\rm meV}$, broadly consistent with the limits we obtain. Galactic axion searches can also be performed by observing a region of sky that is (near-)blank extragalactically, and searching for line emission from the Milky Way's own DM halo. Because the COMAP data are high-pass filtered both spatially and spectrally to mitigate atmospheric contamination, such searches are not possible with COMAP, but could be viable with LIM experiments that do not high-pass filter spatially.

\section{Summary and conclusions}\label{sec:conclusions}

We explore a novel strategy for studying DM decay through LIM stacking, and apply this strategy to data from the COMAP experiment. Our technique utilizes existing galaxy catalogues as tracers for DM overdensities within the COMAP LIM data. We coadd the LIM data at the positions of the galaxies to perform a blind spectral-line search at a range of rest frequencies $88-151\, \text{GHz}$, corresponding to axion masses $0.7-1.2\,\mathrm{meV}$. There is no evidence for spectral-line emission in this frequency range. Assuming all DM is made of axion particles which undergo two-photon decay, we find an upper limit on the axion decay rate of $\Gamma < 3.8\times10^{-29}\,\mathrm{s^{-1}}$. We use these values to obtain constraints on the axion-photon coupling constant $|g_{a\gamma \gamma}| <  9.0\times 10^{-8}\,\mathrm{GeV^{-1}}$. These are the first observational constraints to be placed on axion DM using LIM.

As a constraint on axion DM, this is the deepest limit currently available for this axion mass range. With the inclusion of lower-redshift galaxies (for which observational data are readily available), we expect to improve this limit further in future work, after adjusting both our determination of $\Sigma_\mathrm{DM}$ and of the optimal stack parameters to the lower redshifts. While COMAP itself is unlikely to obtain a unique limit on \gagamma, stacking-based LIM analyses in general are likely to be highly competitive. Our stack-based limit is comparable to those forecast for the power spectrum and VID by \cite{bernal2021_limLORRI} for COMAP. We expect stacking to be a competitive strategy for axion searches using other LIM experiments, particularly those targeting higher-frequency, lower-redshift spectral lines.

\begin{acknowledgements}
This material is based upon work supported by the National Science Foundation under Grant Nos.\ 1517108, 1517288, 1517598, 1518282, 1910999, and 2206834, as well as by the Keck Institute for Space Studies under `The First Billion Years: A Technical Development Program for Spectral Line Observations'. DD acknowledges the support of the Trottier Space Institute Postdoctoral Fellowship program. PCB was supported by the US Department of Energy under Grant DE-SC0025879.
JG acknowledges support from the Keck Institute for Space Science, NSF AST-1517108 and University of Miami. GAH acknowledges the funding from the Dean’s Doctoral Scholarship by the University of Manchester. SM acknowledges support from the U.S.~Department of Defense through the Science, Mathematics, and Research for Transformation (SMART) Scholarship-for-Service Program. This work was supported by the National Research Foundation of Korea (NRF) grant funded by the Korea government (MSIT) (RS-2024-00340759). This research has received funding from the Research Council of Norway under grant agreement number 357701 (\textsc{COMAP}). The current work has received funding from the European Union’s Horizon 2020 research and innovation programme under grant agreement numbers 819478 (ERC; \textsc{Cosmoglobe}) and 101141621 (ERC; \textsc{Commander}). This article reflects the views of the authors only. The funding body is not responsible for any use that may be made of the information contained therein.

HETDEX is led by the University of Texas at Austin McDonald Observatory and Department of Astronomy with participation from the Ludwig-Maximilians-Universit\"at M\"unchen, Max-Planck-Institut f\"ur Extraterrestrische Physik (MPE), Leibniz-Institut f\"ur Astrophysik Potsdam (AIP), Texas A\&M University, The Pennsylvania State University, Institut f\"ur Astrophysik G\"ottingen, The University of Oxford, Max-Planck-Institut f\"ur Astrophysik (MPA), The University of Tokyo, and Missouri University of Science and Technology. In addition to Institutional support, HETDEX is funded by the National Science Foundation (grant AST-0926815), the State of Texas, the US Air Force (AFRL FA9451-04-2- 0355), and generous support from private individuals and foundations.

Observations for HETDEX were obtained with the Hobby-Eberly Telescope (HET), which is a joint project of the University of Texas at Austin, the Pennsylvania State University, Ludwig-Maximilians-Universit\"at M\"unchen, and Georg-August-Universit\"at G\"ottingen. The HET is named in honor of its principal benefactors, William P. Hobby and Robert E. Eberly. The Visible Integral-field Replicable Unit Spectrograph (VIRUS) was used for HETDEX observations. VIRUS is a joint project of the University of Texas at Austin, Leibniz-Institut f\"ur Astrophysik Potsdam (AIP), Texas A\&M University (TAMU), Max-Planck-Institut f\"ur Extraterrestrische Physik (MPE), Ludwig-Maximilians-Universit\"at M\"unchen, Pennsylvania State University, Institut f\"ur Astrophysik und Geophysik G\"ottingen, University of Oxford, and the Max-Planck-Institut f\"ur Astrophysik (MPA).

The authors acknowledge the Texas Advanced Computing Center (TACC) at The University of Texas at Austin for providing high performance computing, visualization, and storage resources that have contributed to the research results reported within this paper. URL: \url{http://www.tacc.utexas.edu}

This research used data obtained with the Dark Energy Spectroscopic Instrument (DESI). DESI construction and operations is managed by the Lawrence Berkeley National Laboratory. This material is based upon work supported by the U.S. Department of Energy, Office of Science, Office of High-Energy Physics, under Contract No. DE–AC02–05CH11231, and by the National Energy Research Scientific Computing Center, a DOE Office of Science User Facility under the same contract. Additional support for DESI was provided by the U.S. National Science Foundation (NSF), Division of Astronomical Sciences under Contract No. AST-0950945 to the NSF’s National Optical-Infrared Astronomy Research Laboratory; the Science and Technology Facilities Council of the United Kingdom; the Gordon and Betty Moore Foundation; the Heising-Simons Foundation; the French Alternative Energies and Atomic Energy Commission (CEA); the National Council of Humanities, Science and Technology of Mexico (CONAHCYT); the Ministry of Science and Innovation of Spain (MICINN), and by the DESI Member Institutions: www.desi.lbl.gov/collaborating-institutions. The DESI collaboration is honored to be permitted to conduct scientific research on I’oligam Du’ag (Kitt Peak), a mountain with particular significance to the Tohono O’odham Nation. Any opinions, findings, and conclusions or recommendations expressed in this material are those of the author(s) and do not necessarily reflect the views of the U.S. National Science Foundation, the U.S. Department of Energy, or any of the listed funding agencies.

\end{acknowledgements}

\bibliography{sample631,cajohare_axionrefs,generic_lim}{}

\end{document}